\documentclass[runningheads]{llncs}

\usepackage[T1]{fontenc}
\usepackage{graphicx}
\usepackage{amsmath, dsfont}
\usepackage{amssymb}
\usepackage{multirow}
\usepackage{booktabs}
\usepackage{tabularx}
\usepackage{cite}
\usepackage{algorithm}
\usepackage{algpseudocode}
\usepackage{orcidlink}
\usepackage{subcaption}
\usepackage{soul}
\usepackage{lipsum}

\begin{document}

\title{Reusable modelling pattern for \\multidisciplinary design optimisation}
\titlerunning{Reusable modelling pattern for multidisciplinary design optimisation}

\author{Sebastian Ellmaier\inst{1,2}\orcidlink{0009-0006-8121-2604} \and Marc-Eric Vogt\inst{2}\orcidlink{0000-0003-3476-9240} \and \\Thomas Bäck \inst{1}\orcidlink{0000-0001-6768-1478} \and
Anna V. Kononova\inst{1}\orcidlink{0000-0002-4138-7024}}
\authorrunning{S. Ellmaier et al.}

\institute{LIACS, Leiden University, Leiden, The Netherlands\\
\email{\{m.r.ellmaier,t.h.w.baeck,a.kononova\}@liacs.leidenuniv.nl} \and
BMW Group, Munich, Germany}

\maketitle
\paragraph{\textbf{Motivation.}} Engineering optimisation is often presented as a question of choosing an optimisation algorithm. In practice, however, the more difficult task, particularly in multidisciplinary design optimisation, is deciding how the engineering problem itself should be represented. Variables, constraints, objectives and analyses must be organised into an optimisation problem, while interactions between subdisciplines must be captured without making the resulting formulation intractable. 
These modelling decisions are driven as much by available expertise, organisational structure and simulation infrastructure as by mathematical considerations.

As a result, successful optimisation workflows are often highly application-specific. The way a problem is decomposed, how interactions between disciplines are represented and how consistency is maintained are rarely documented beyond individual case studies or software implementations. We argue that the abstractions underlying distributed design optimisation provide a useful lens for structuring this knowledge, exposing recurring modelling patterns and enabling systematic reuse across application domains. 

\paragraph{\textbf{Example}.}
Consider an example of multidisciplinary design optimisation: 
\begin{quote}
\textbf{Conceptual design of a supersonic business jet:} considering aerodynamic lift and drag, wing and tail structural integrity, and engine thermal limits, determine wing geometry, engine throttle, cruise speed, and altitude to minimise the weight of the jet such that its range is still above 2000 miles.
\end{quote}

\begin{figure}[t]
    \centering
    \includegraphics[width=0.87\textwidth]{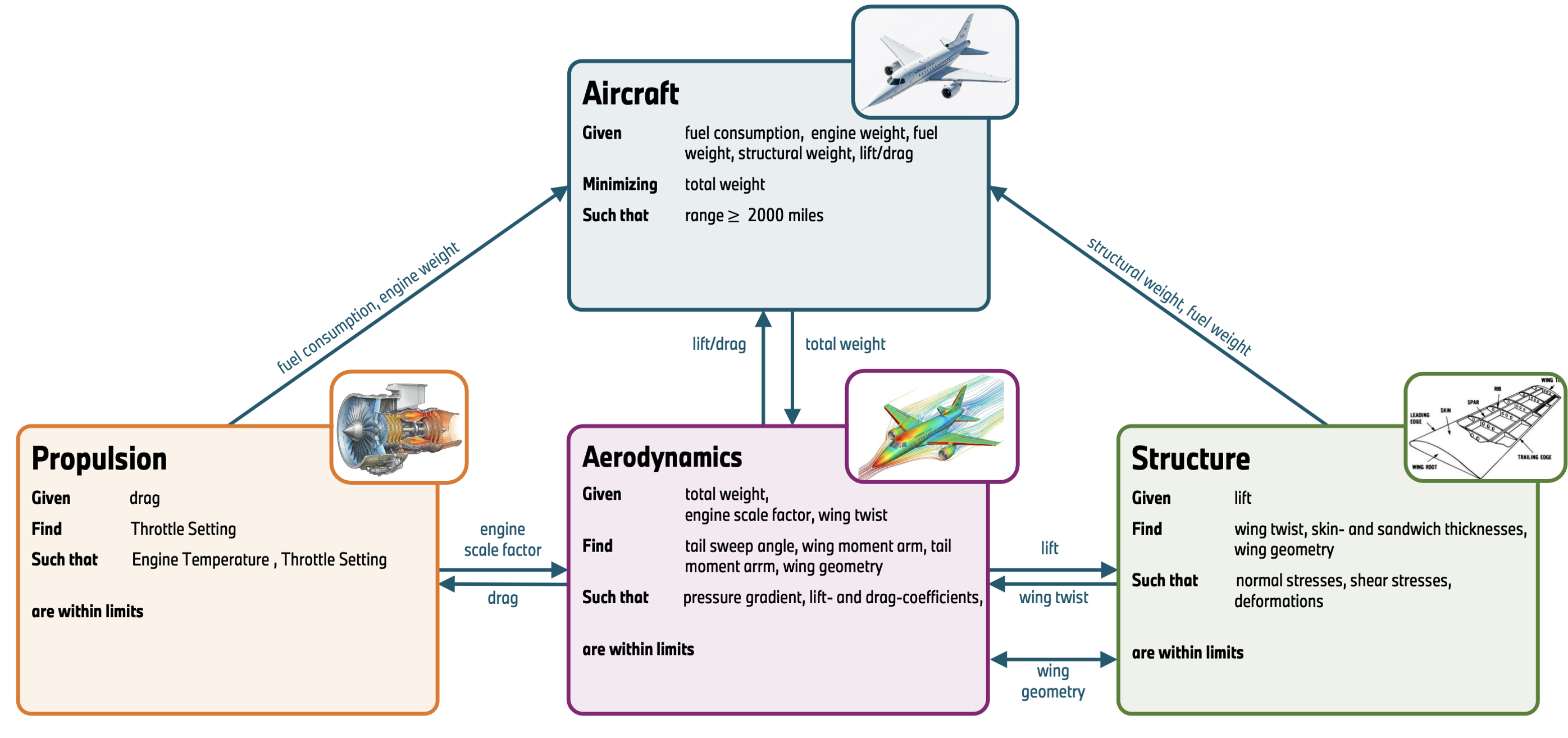}
    \caption{Multidisciplinary representation of the supersonic business jet design problem, showing disciplinary interactions and coupling variables (adapted from~\cite{MDO_McGillDMDOipynb}).}
    \label{fig:2}
\end{figure}

While being deliberately simplified, this example exhibits the defining characteristics of multidisciplinary design optimisation: interacting disciplines, shared design variables, competing constraints and a system-level objective that cannot be evaluated by any discipline in isolation. As illustrated in Figure~\ref{fig:2}, each discipline requires information produced by others. 
The challenge therefore lies not only in selecting an optimisation algorithm, but first in choosing an appropriate problem formulation. Different formulations expose different trade-offs between scalability, reuse of disciplinary expertise and system-level consistency.

\paragraph{\textbf{Approaches to multidisciplinary design optimisation.}}
\begin{enumerate}
    \item \textbf{Monolithic.} The most straightforward approach is to solve the entire system as a single optimisation problem. While conceptually simple, this formulation scales poorly with increasing system complexity. In practice, it requires the integration of numerous simulation tools with different interfaces, input and output formats, licences, execution times and failure modes. Moreover, expertise spanning all disciplines is rarely available beyond a small number of system architects or domain integrators.
    A further challenge is objective aggregation. Information originating from different disciplines is typically combined into a single objective, most commonly using weighted sums of objectives or penalties. Although widely used, weighted sums are not a universal solution, as they require application-specific trade-offs between competing disciplinary objectives. Multiobjective optimisation avoids explicit aggregation, but shifts more responsibility to the optimiser, which must adequately explore a potentially multimodal design space. This additional effort is often difficult to justify, since engineering practice rarely requires the complete set of non-dominated solutions. Bounded-archive variants of multiobjective optimisation or inclusion of multicriteria decision-making techniques can partly reduce the burden of handling large Pareto sets, but they are underdeveloped and do not address the underlying problem formulation.

    \item \textbf{Fragmented.} A second approach follows the ``natural joints'' of the problem by partitioning it according to engineering disciplines or organisational responsibilities. Each discipline optimises its own ``native'' variables while treating ``foreign'' variables as fixed, independent or constraining only selected ``foreign'' key performance indicators. This allows every discipline to use its own tools, expertise and optimisation procedures without requiring a unified system model. 
    The consensus design is then assembled from the resulting subtask solutions. In practice, this often involves ranking subsystems according to their influence on the overall system, examining alternative solutions in this order and performing local re-optimisation where necessary. With a bit of luck, this iterative process converges to an acceptable compromise between the disciplines. In reality, however, such readjustment is far from trivial and remains part of the state of the art in systems engineering.
    Parallels can be drawn with monolithic multiobjective optimisation: both seek a compromise between competing disciplinary objectives, yet neither provides a universal, scalable or easily reusable methodology for multidisciplinary design optimisation.

    \item \textbf{Distributed.} A distributed formulation augments the original optimisation problem in two ways. First, the problem is \emph{decomposed} by introducing local copies of coupling variables into every subproblem that depends on them. Each discipline can therefore optimise its own native variables while using its preferred models, tools and optimisation algorithms. Second, a \emph{coordination} mechanism is introduced to ensure consistency between the local copies and recover system-level optimality.
    Each subproblem repeatedly solves its own optimisation problem, exchanges selected coupling quantities with neighbouring subproblems or a dedicated coordinator and updates its coordination terms until convergence. Depending on the chosen formulation, coordination may rely on penalties and multipliers, explicit coupling constraints, sensitivity information, target cascades or a controller problem.
    Unlike the fragmented approach, coupling is not hidden but represented explicitly as part of the optimisation problem. At the same time, the decomposition can still follow the ``natural joints'' of the engineering organisation, existing software infrastructure or available expertise. This inevitably introduces computational overhead and additional modelling complexity, but provides a systematic mechanism for reconciling local and system-level objectives while remaining scalable to substantially larger multidisciplinary design problems.
\end{enumerate}

\paragraph{\textbf{Towards reusable distributed optimisation.}}
The distributed approach offers an attractive compromise between scalability, reuse of disciplinary expertise and system-level consistency. Nevertheless, its adoption in engineering practice remains limited. Although a rich body of multidisciplinary design optimisation architectures already exists~\cite{Ellmaier2026_wip}, practitioners still lack systematic guidance on when and why particular approaches should be preferred. A major reason is that existing frameworks tightly couple problem definitions, coordination mechanisms, optimisation algorithms and execution models. As a result, individual design choices cannot easily be studied in isolation, making fair benchmarking difficult, hindering the reuse of problem definitions and limiting the transfer of modelling knowledge between engineering domains.

\begin{figure}[t]
    \centering
    \includegraphics[width=0.87\textwidth,trim=0mm 0mm 0mm 0mm,clip]{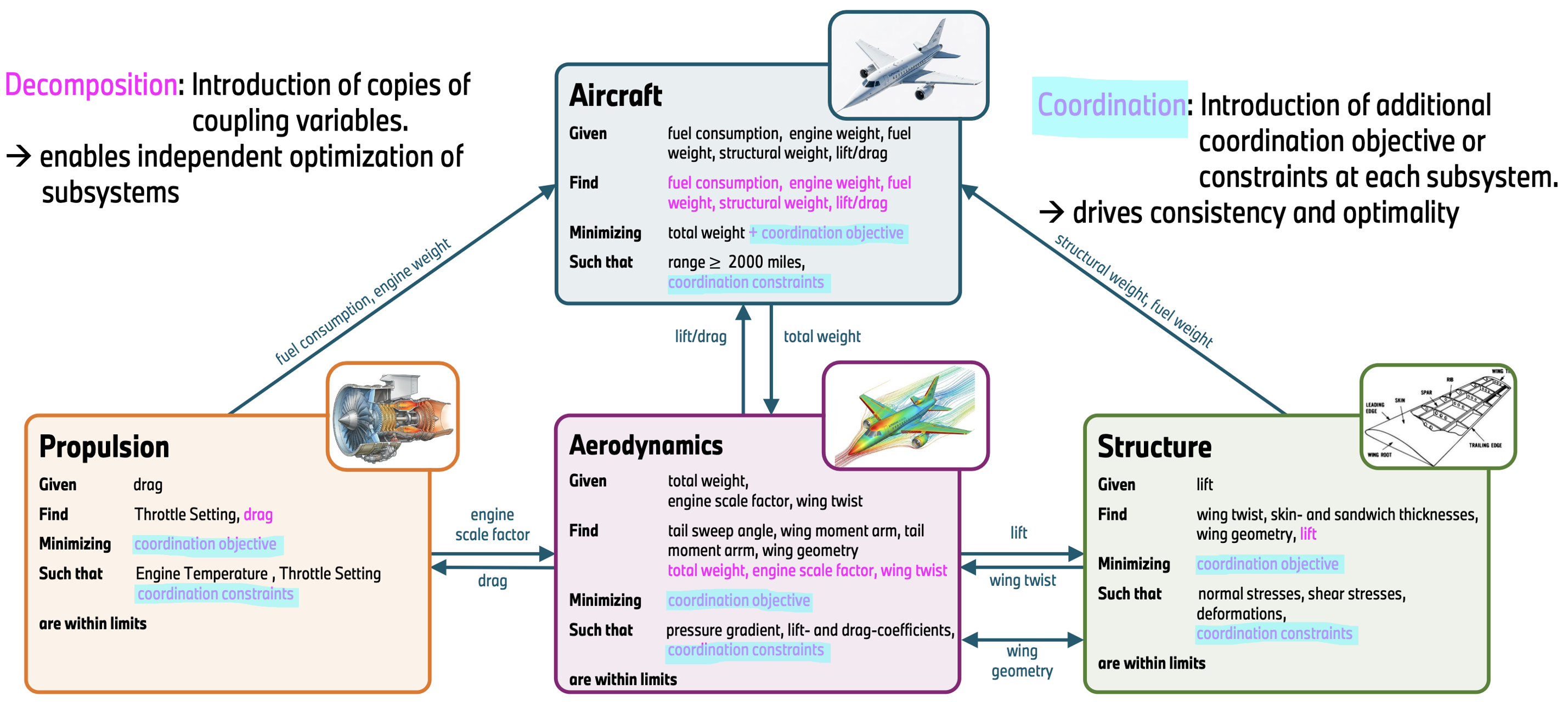}
    \caption{Decomposition into subtasks and coordination of their solutions in the distributed approach applied to the supersonic business jet design problem.}\label{fig:3}
\end{figure}

We therefore argue that the fundamental abstractions of distributed design optimisation--coupling, decomposition and coordination--should be represented independently of their implementation. Figure~\ref{fig:3} illustrates the level at which such reusable problem descriptions should be expressed, allowing coordination methods, optimisation algorithms and execution environments to be exchanged without redefining the underlying engineering problem.


\paragraph{\textbf{From implementations to patterns.}} The focus of this paper is the conceptual abstraction. Its modular software realisation is presented separately in the \emph{DistributedDesignOptimizer} framework~\cite{Ellmaier2026_DDO}. Much like software design patterns capture reusable solutions to recurring software design problems~\cite{GoF}, we argue that coupling, decomposition and coordination can be viewed as reusable modelling patterns for multidisciplinary optimisation. Applying such a pattern transforms an engineering problem into a distributed optimisation formulation while remaining independent of the coordination architecture, optimisation algorithms and execution environment used to solve it.

In this view, modelling patterns form an intermediate layer between engineering problems and their implementations. The same problem formulation can therefore be realised using different multidisciplinary design optimisation architectures, coordination methods and subtask optimisation algorithms without reformulation~\cite{Ellmaier2026_wip}. At the same time, coupling variables, coordination objectives and constraints become natural objects of run-time and post-run analysis, enabling systematic benchmarking, reproducible experimentation and the transfer of modelling knowledge across application domains. 

\small
\vspace{1mm}
\textbf{This extended abstract accompanies a talk presented at the \href{https://tai-src.github.io/how-to-tailor/events/ppsn26/}{PPSN 2026 Workshop: Tailoring Optimization Approaches with Domain Knowledge}.}
\vspace{-3mm}

\bibliographystyle{splncs04}
\bibliography{references}

@online{MDO_McGillDMDOipynb,
  title = {{{MDO}}\_{{McGill}}/{{DMDO}}.Ipynb at {{DEV}} {$\cdot$} {{Ahmed-Bayoumy}}/{{MDO}}\_{{McGill}}},
  url = {https://github.com/Ahmed-Bayoumy/MDO_McGill/blob/DEV/DMDO.ipynb},
  urldate = {2025-07-16},
  langid = {english},
  organization = {GitHub}
}

@unpublished{Ellmaier2026_wip,
  author = {Sebastian~Ellmaier and Akilesh~Raveendran and Marc-Eric~Vogt and Thomas~B\"ack and Anna~V.~Kononova},
  title = {Distributed Optimization for Multidisciplinary Engineering Design},
  note = {Journal manuscript in preparation},
  year = {2026}
}

@book{GoF,
  author    = {Gamma, Erich and Helm, Richard and Johnson, Ralph and Vlissides, John},
  title     = {Design Patterns: Elements of Reusable Object-Oriented Software},
  publisher = {Addison-Wesley},
  year      = {1995}
}

@unpublished{Ellmaier2026_DDO,
  author = {S. Ellmaier and A.-J. de Wit and A. Raveendran and M.-E. Vogt and T. B{\"a}ck and A.V. Kononova},
  title  = {{DistributedDesignOptimizer}: A Modular Python Framework for Setup, Execution and Processing of Distributed Design Optimization},
  note   = {accepted for WCCM-ECCOMAS 2026},
  year   = {2026},
  month = july
}
\end{document}